\documentclass[]{aa} 
\usepackage{graphicx}
\usepackage{txfonts}
\usepackage[]{hyperref}
\usepackage{xcolor}

\newcommand{\orcid}[1]{\href{https://orcid.org/#1}{\includegraphics[width=10pt]{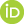}}}
\newcommand{\gaia}{{\em Gaia}}
\newcommand{\gmag}{{\ensuremath{G}\xspace}}

\begin{document} 

   \title{Gaia Data Release 4: Source environment analysis}
   \titlerunning{Source environment analysis}

 \author{D.~L.~Harrison\inst{\ref{inst1}}\orcid{0000-0001-8687-6588}  
\and P.~W.~Burgess\inst{\ref{inst1}}\orcid{0009-0002-6668-4559}
\and P.~J.~Osborne\inst{\ref{inst1}}\orcid{0000-0003-4482-3538} 
\and D.~Teyssier\inst{\ref{inst2}}\orcid{0000-0002-6261-5292}
\and A.~Mora\inst{\ref{inst3}}
\and M.~Riello\inst{\ref{inst1}}\orcid{0000-0002-3134-0935}
\and D.~W.~Evans\inst{\ref{inst1}}\orcid{0000-0002-6685-5998} 
\and M.~Davidson\inst{\ref{inst4}}\orcid{0000-0001-9271-4411}
% then alphabetical
\and F.~De~Angeli\inst{\ref{inst1}}\orcid{0000-0003-1879-0488} 
\and C.~Fabricius\inst{\ref{inst5},\ref{inst6},\ref{inst7}}\orcid{0000-0003-2639-1372} 
\and F.~van~Leeuwen\inst{\ref{inst1}}\orcid{0000-0003-1781-4441} 
\and N.~A.~Walton\inst{\ref{inst1}}\orcid{0000-0003-3983-8778} 
   }

    % List of institutions
    %1
    \institute{Institute of Astronomy, Madingley Road, Cambridge, CB3 0HA, UK. \email{ dlh@ast.cam.ac.uk}\label{inst1}
    \and %2
    European Space Agency (ESA), European Space Astronomy Centre (ESAC), Camino bajo
del Castillo, s/n, 28692 Villanueva de la Cañada, 28692 Madrid, Spain \label{inst2}
    \and %3
    Telespazio UK S.L. for European Space Agency (ESA), European Space Astronomy Centre
(ESAC), Camino bajo del Castillo, s/n, 28692 Villanueva de la Cañada, 28692 Madrid, Spain \label{inst3}
    \and %4
    Institute for Astronomy, University of Edinburgh, Royal Observatory, Blackford Hill, Edinburgh EH9 3HJ, United Kingdom \label{inst4}
    \and %5
    Institut d'Estudis Espacials de Catalunya (IEEC), c. Esteve Terradas 1, 08860 Castelldefels
(Barcelona), Spain \label{inst5}
    \and %6
    Institut de Ciències del Cosmos (ICCUB), Universitat de Barcelona (UB), Martí i Franquès
1, 08028 Barcelona, Spain \label{inst6}
    \and %7
    Departament de Física Quàntica i Astrofísica (FQA), Universitat de Barcelona (UB), c. Martí
i Franquès 1, 08028 Barcelona, Spain\label{inst7}
    }
    
   \date{Received ; accepted }

%-------------------------------------------------------------------
% \abstract{}{}{}{}{} 
% 5 {} token are mandatory
 
  \abstract
  % context heading (optional)
  % {} leave it empty if necessary  
   {To produce the best possible \gaia{} catalogue, the contaminating effects of close companions must be addressed. This analysis is performed by the Source Environment analysis pipeline (SEAPipe).}
  % aims heading (mandatory)
   {To describe the processing performed on the cycle~4 data by SEAPipe and the integration of its results into the fourth data release of the \gaia{} catalogue and archive.}
  % methods heading (mandatory)
   {We outline the methods used by SEAPipe to discover and characterise companions, and those of the Source Consolidator and Consolidation Integrator whose combined analysis evaluates which companion sources are rediscoveries and which are unique and consequently which data should be propagated into the \gaia{} catalogue.}
  % results heading (mandatory)  
   {We describe the SEAPipe performance in cycle~4 and provide an analysis of the sensitivity of SEAPipe to the discovery of companion sources as a function of their magnitude and positional offsets from their associated \gaia{} source. This represents an approximation to the selection function of SEAPipe.
   We report on issues discovered in the cycle~4 processing during its validation, and on the contributions which SEAPipe makes to this \gaia{} data release.
   }
  % conclusions heading (optional), leave it empty if necessary 
   {}


   \maketitle
%-------------------------------------------------------------------
% introduction
\section{Introduction}
\label{sec:introduction}

To achieve the full potential of the \gaia{} mission \citep{The_Gaia_mission}, it is necessary to find the undetected bound or chance projection companions of the \gaia{} sources which are detected on-board the satellite. 
If these companions remain unaccounted for they may contaminate the measurements of these \gaia{} sources.
This contamination can affect the flux measurements, biasing the flux measurement or even inducing fictitious variability that correlates with the scanning directions.
Positions can also be affected; the measured position may be that of the photocentre of the \gaia{} source detected on-board and its unknown companion.
Consequently, the presence of companions should be investigated in the on-ground processing. If any companion is found, its measurements should be disentangled from those of the on-board detected \gaia{} source.
In this work, the on-board detected \gaia{} source is referred to as the primary or parent source, while the companions found in the on-ground processing are referred to as secondary sources.
The processing package with the responsibility of performing this on-ground processing task is known as the source environment analysis pipeline or SEAPipe.
Its goal is the detection of secondary sources in the vicinity of the primary \gaia{} sources, and the measurement of the mean positions, proper motions, parallaxes, and brightness of these sources (both primary and secondary) so as to attain the best possible astrometric and photometric accuracy for the \gaia{} results.
The algorithmic methods used by SEAPipe have been previously described in \cite{seapipe_methods}, consequently this paper focuses specifically on the processing applied to the fourth \gaia{} data release, DR4, and how its results were integrated into the \gaia{} DR4 catalogue.

This paper is organised as follows, Sect.~\ref{sec:seapipe_results} presents the SEAPipe cycle~4 analysis, 
Sect.~\ref{sec:scon} describes how the sources found by SEAPipe are integrated in the \gaia{} catalogue, while Sect.~\ref{sec:agis_comparison} compares the SEAPipe astrometric parameter results with those from AGIS (astrometric global iterative solution).
Finally, we conclude in Sect.~\ref{sec:disscussion}.
%
%-------------------------------------------------------------------

\section{SEAPipe}
\label{sec:seapipe_results}

By design the \gaia{} scanning law is such that from the perspective of an individual source the \gaia{} focal plane transits it in multiple different orientations over the course of the mission. SEAPipe uses this to its advantage, taking the data obtained from each pass which is one-dimensional for the majority of \gaia{} sources, and reconstructs a two-dimensional image in the vicinity of each primary \gaia{} source.
This image reconstruction is the starting point of all the SEAPipe analysis.
Each image is examined for the presence of companions and whether the primary source is consistent with being a point source or not.
The results of this first step determine what happens next.
Only if companions are detected and the primary is point-like does the analysis proceed all the way to assessing the astrometric parameters for all sources present.

It is useful for readers unfamiliar with \gaia{} to briefly describe the \gaia{} scanning strategy and terminology, we do this in Sect.~\ref{sec:gaia_need_to_knows_for_seapipe}. 
In Sect.~\ref{sec:seapipe_overview} we provide a more detailed summary of the SEAPipe methodology,  before moving on to the specifics of the \gaia{} DR4 processing in Sect.~\ref{sec:cycle4_overview}.
We discuss the photometric results in Sect.~\ref{sec:photometry} and the injection-recovery tests used to evaluate the performance of SEAPipe in cycle~4 in Sect.~\ref{sec:mcqa}.

\subsection{\gaia{} need to knows}
\label{sec:gaia_need_to_knows_for_seapipe}
The key features of the \gaia{} scanning law are set by the desire to achieve the best possible 
astrometric accuracy. \gaia{} spins at 60 ${\rm arcsec\,s}^{-1}$, maintaining its spin axis at an angle of $45^{\circ}$ to the Sun, while it slowly precesses around the solar direction, completing a full revolution every 63 days.
This scanning law is such that the ecliptic latitude of the source is the most important factor in determining its coverage in terms of the number of passes it receives and in the distribution of the orientations of those passes.
The peak in terms of the total number of passes occurs at ecliptic latitudes of $+45^{\circ}$ and $-45^{\circ}$, where a source may have 5 times the number of observations than one at low ecliptic latitudes.
Above and below these ecliptic latitudes the orientations at which the focal plane passes over a source are distributed fairly uniformly, whereas in between these latitudes a gap in coverage opens up and increases in size towards the ecliptic plane.
At very low ecliptic latitude most passes occur in one of two roughly orthogonal orientations, in which the actual directions are dependent on the ecliptic longitude.
The impact of these different coverages in terms of finding companion sources will be discussed later in Sect.~\ref{sec:mcqa}.

\gaia{} has two telescopes, and hence two fields of view (FoVs), which are projected onto a shared focal plane. 
This focal plane consists of 106 charge-coupled devices (CCDs) arranged in seven across-scan (AC) rows and 17 along-scan (AL) strips; a schematic illustration of which may be found in \cite{The_Gaia_mission}, which shows the locations of the 
14 star-mapper (SM) and 62 astrometric field (AF) CCDs whose data is used by SEAPipe.
In the previous discussion a pass over a given source or location meant a pass of the full focal plane. In \gaia{} terminology this is referred to as a FoV transit.
A FoV transit will contain observations from multiple CCDs. 
For the data rate to be manageable, not all of these CCD data can be transmitted back to Earth.
Regions of the CCDs, known as windows, are assigned by an on-board detection algorithm around the sources it detects.
These windows are composed of samples which are evaluated using the data in the CCD pixels, this may either be directly with a one-to-one relation between samples and CCD pixels, or pixels may be binned together to form a sample.
A CCD pixel is rectangular and subtends $\sim 59$~mas in AL and $\sim 177$~mas in AC.
The size and the level of binning of these windows depends on the CCD and the instantaneous on-board estimate of the magnitude of the detected source; the complete description of window sizes and binning may be found in 
\cite{2026gdr4.reptE...1B}.
Here we will only discuss the data important for SEAPipe.
All windows have the same size, of 12 pixels, in the AC direction. The SM windows are the largest and remain the same size for all magnitudes (80 pixels in AL); however the number of pixels forming one sample changes for fainter sources.
This transition occurs when the on-board \gmag-magnitude is estimated to be 13.
This transition is very important for SEAPipe, as this is also when the binning of the AF windows changes.
For sources brighter than this limit the AF windows are two-dimensional and their samples are the CCD pixels, while for fainter sources these two dimensional data are reduced to one dimension, by binning these pixel data in the AC direction.
The AF windows remain the same size (18 pixels in AL) on the CCD across this transition, but this binning dramatically reduces the data volume required to be transmitted back to Earth.
Another transition occurs when the on-board \gmag-magnitude is estimated to be 16. 
Here the size of the AF windows in the AL direction is reduced from 18 to 12 pixels.

This window data alone is not sufficient, SEAPipe also needs the local plane coordinates (LPCs) for this window data.
The LPCs are described in \cite{DR4-DPACP-208} and they provide information relating to the sky location of the windows. The positions are provided with respect to a reference position ($\alpha_0$, $\delta_0$) which is the barycentric geometric position of the primary source, to which the window belongs, at the reference epoch of the \gaia{} DR4 catalogue.

\subsection{SEAPipe methods overview}
\label{sec:seapipe_overview}

As previously described the first algorithm performed in SEAPipe is the image reconstruction. The algorithm used is documented in \cite{harrison11}. 
The main challenge of the image reconstruction was finding an inexpensive procedure to handle the mainly one-dimensional data, and prevent the flux from the primary source spilling over into the full image and hence preventing the discovery of faint companions.
The algorithm stacks the window samples contributing to a given output image pixel with a  weighting system designed to minimise the contamination in the reconstructed image pixel from the one dimensional samples dominated by the flux from the primary source. 
This proceeds by forming an initial value for a reconstructed image pixel by uniformly weighting the lowest value samples contributing to that pixel. The fraction of the total number of samples used in deciding which samples are part of this lowest values set is user defined. The remaining samples are now included with a weighting scheme which progressively down weights their contribution based on how much they differ from the initial value.
This effectively reduces the contamination in the reconstructed image due to the primary source. However, the resultant images do not preserve the flux present in the window data and so the use of these reconstructed images is limited to discovery and initial estimates which was the goal for this step of the SEAPipe processing.

The next step in the pipeline is the analysis of the reconstructed image; this is performed using the image segregation algorithm described in \cite{seapipe_methods}.
Its goal is to establish whether a given primary \gaia{} source has any companions, and to provide initial positions and magnitudes for the sources present.
While the on-board detection algorithm is designed to minimise the detection of galaxies, they are still detected.
Hence, this step also needs to assess whether the  primary \gaia{} source is consistent with being a point source or whether it is extended. 
In the cycle~4 analysis, if primary \gaia{} source is found to be extended and or have no companions this is where the SEAPipe processing for this source ends.
If however the primary \gaia{} source is found to be point-like and has a companion(s) SEAPipe proceeds to the image parameter analysis step.

The image parameter analysis uses a least squares analysis to fit a model given the mean fluxes, positions, proper motions and parallaxes of the primary and secondary sources to the data.
To do this it uses the \gaia{} ELSFs described in \cite{DR4-DPACP-195}, to predict the window sample values given the source parameters.
To perform this analysis we need to know the total number of sources to include in the model as well as the initial values to use for the parameters.
The number of sources and their positions and fluxes are provided by the image segregation as described above.
To complete the initialisation of these parameters for the secondary sources the proper motions and parallax values of the primary source are used.
In practice this is only necessary for the companions of high proper motion primaries.
To understand why we must first explain that the image reconstruction stacks the windows based on the LPC centroid \citep{DR4-DPACP-208} position of the primary source. 
This is necessary for sources with significant proper motions as stacking on the catalogue reference position would likely result in the primary source being misclassified as extended (due to elongation in the image due to the source motion) or in extreme cases there being no reconstructed image as the windows may not stack on top of one another.
By stacking on the co-moving position of the primary source, this issue is removed. 
Consequently, in the case of high proper motion primaries, any companion sources are likely to have similar motions
in order to have been detected in the image in the first place and initialising with zeros for these parameters is likely to cause the analysis to fail to converge.

\subsection{Cycle 4 processing}
\label{sec:cycle4_overview}

As described above in Sect.~\ref{sec:seapipe_overview}, SEAPipe consists of three main algorithms: image reconstruction, image segregation and image parameter analysis.
However, the first step in the processing, is to gather all the available data per source and to assess whether it is processable by SEAPipe.
Processable sources must have at least ten \textit{usable} transits, and an orientation coverage such that the largest angle between two neighbouring transits is $\le 92^{\circ}$. 
Ideally, this constraint would be $\le 90^{\circ}$, but relaxing this threshold to $92^{\circ}$ means all sources, regardless of their position on the sky, are potentially processable by SEAPipe in cycle~4.
Whether a transit is \textit{usable} is determined through a sequence of transit-level and window-level quality checks. 
A transit is rejected if it is truncated, if all acquisition flags are bad, if all gates are complex or missing, if all LPC sample data or LPC centroid position data is missing, or if scan-rate data are missing.
In addition, a transit is only counted as usable if it contains at least one usable window from either SM1/SM2 (with the appropriate field-of-view match) or from AF2 to AF9.
A window is usable only if it has a non-complex non-null gate, more than one window sample value, a non-negative AC position, non-negative signal after local background subtraction, a distance to the last charge injection greater than 50 TDI, and non-missing LPC sample parameters.
For further details and explanation of the motivations behind for these selections see Sect.~2~of~\cite{seapipe_methods}.

Two processing pipelines are described (and compared) in \cite{seapipe_methods}; the vanilla and image subtraction processing pipelines.
The \gaia{} DR4 processing used the vanilla SEAPipe processing pipeline, while it is expected that the image subtraction version will be used for the DR5 processing.

The input data were selected and organized by source. The image reconstruction and image segregation algorithms were executed in a single process and the results persisted to an allow validation and consistency checks at this stage. Image parameter analysis was executed on these \textit{intermediate} results only where segregation indicated additional sources. Splitting processing like this also allowed for better-tuned execution profiles specific to the data and task. 

\begin{table}[]
    \centering
    \begin{tabular}{l|r}
    Process   & Runtime (hours) \\
    \hline
    Input data set generation & 140.5 \\
    Image Reconstruction \& Segregation & 219.5 \\
    Image Parameter Analysis & 301.0 \\
    Validation and post processing & 9.0 \\
    \end{tabular}
        \caption{The runtime in cycle 4 per process for SEAPipe}.
    \label{tab:runtime}
\end{table}

Input data for SEAPipe was formed by combining the astrometric observations, crossmatch data, LPC data, estimated CCD bias levels,
and preprocessed satellite attitude data into an input data set of approximately 286TB.
The SEAPipe execution was carried out on a processing cluster (installed in 2016) consisting of 220 identical nodes providing in total 5280 CPU cores, 55TB RAM and 2.3PB raw disk storage. During processing virtually all resources were assigned to SEAPipe processing. Execution built on Apache Spark 3.2.0 managed using Hadoop 3.3.1 running on Java 11.
Total execution runtime was approximately 670 hours or 28 days. This is broken down per process in Table~\ref{tab:runtime}.

Final success results show slight differences to the counts in the intermediate results. This is due to SEAPipe image parameter analysis sometimes reclassifying a multiple point source back to a single point source. Therefore the final results have 3,443,553 fewer multiple point sources: 3,424,054 were classified as single point sources by the image parameter analysis and added to that total and the remaining 19,499 failed the image parameter analysis. Image parameter analysis only ran on sources specifically identified as multiple point sources in the image segregation run - if the primary was extended or not found, image parameter analysis was not carried out. Note that the environment flag counts were not modified by the correction.

\begin{table*}[]
    \centering
    \begin{tabular}{p{0.25\linewidth}|p{0.7\linewidth}}
    SEAPipe Status &  What it means \\
    \hline
    Empty\allowbreak Reconstructed\allowbreak Image & The reconstructed image is empty; windows are misplaced from the centroid position on which the stacked image is formed.  \\
    Ext\allowbreak Primary\allowbreak Multiple\allowbreak Sources &  The primary source is extended and additional sources were found.\\
    Ext\allowbreak Primary\allowbreak Source &  The primary source is extended, and no other sources were found. \\
    Max\allowbreak Gap\allowbreak Limit\allowbreak Exceeded\allowbreak Image & An image was reconstructed, but the resultant orientation coverage of the data used was not sufficient to produce a reliable image. \\
    Max\allowbreak Gap\allowbreak Limit\allowbreak Exceeded\allowbreak Transits & No image reconstruction was attempted, as the largest angle between neighbouring transits (in orientation) exceeded $92^{\circ}$. \\
    Multiple\allowbreak Point\allowbreak Sources &  Multiple point sources were found. \\
    No\allowbreak Primary\allowbreak Found\allowbreak Multiple &  Multiple sources were found, but none are within $0.2^{\prime\prime}$ of the image centre.\\
    No\allowbreak Primary\allowbreak Found\allowbreak Single &  A single source was found, but it is more than $0.2^{\prime\prime}$ from the image centre.\\
    No\allowbreak Sources\allowbreak Found &  No sources were found in the image.\\
    Not\allowbreak Enough\allowbreak Usable\allowbreak Transits &  No image reconstruction was attempted as there were not enough usable transits.\\
    Single\allowbreak Point\allowbreak Source & A single point source was found. \\
    \end{tabular}
    \caption{A description of the SEAPipe statuses represented in ~\autoref{tab:intermediate_stats}.}
    \label{tab:status_meanings}
\end{table*}

Table~\autoref{tab:status_meanings} describes the possible outcomes of the intermediate processing (image reconstruction and segregation), while Table~\autoref{tab:intermediate_stats} shows the number and percentage of sources with these outcomes. 
The \texttt{NotEnoughUsableTransits} value of 38.8\% shown in \autoref{tab:intermediate_stats} is expected and is consistent with the overall crossmatch data: 955,347,662 sources (34.2\% of the total) had fewer than 10 FoV transits matched to them in \gaia{} DR4 and hence could never qualify for SEAPipe processing. 
This number is also in agreement with the number of 2p and no-solution cases as determined by AGIS.
The status {\it Not attempted} in Table~\ref{tab:intermediate_stats} refers to sources where the input astrometry for that source contained non-finite errors and therefore was deemed unusable regardless of how many usable FoV transits were available for those sources.
Table~\ref{tab:final_initial_env_flag} describes the final environment classifications produced by SEAPipe for successfully processed sources.
Table~\ref{tab:final_failure_status} describes the final failure result codes produced
by SEAPipe and maps them to the more detailed internal failure status producing each code.

\begin{table}[]
    \centering
    \begin{tabular}{l | r | r}
    SEAPipe Status & Count & \% of total \\ \hline
    EmptyReconstructedImage & 5,254 & 0.0002 \\
    ExtPrimaryMultipleSources & 712,224 & 0.0255 \\
    ExtPrimarySource & 6,624,111 & 0.2372 \\
    MaxGapLimitExceededImage & 1,162,530 & 0.0416 \\
    MaxGapLimitExceededTransits & 89,134,440 & 3.1913 \\
    MultiplePointSources & 110,139,646 & 3.9434 \\
    NoPrimaryFoundMultiple & 3,469 & 0.0001 \\
    NoPrimaryFoundSingle & 1,774,791 & 0.0635 \\
    NoSourcesFound & 231,126,561 & 8.2752 \\
    NotEnoughUsableTransits & 1,083,059,107 & 38.7775 \\
    SinglePointSource & 1,257,552,092 & 45.0250 \\
    \hline
    Not attempted & 11,715,343 &	0.4195 \\
    \hline
    Total & 2,793,009,568 & 100.0000 \\
    \end{tabular}
    \caption{The number and percentage of sources by SEAPipe status. The sources which were not attempted, had non-finite errors on position (NaN or INF).}
    \label{tab:intermediate_stats}
\end{table}

\begin{table}[]
\centering
\begin{tabular}{l|r}
Environment Flag & Count \\ \hline
0: Single Point Source & 1,260,976,146 \\
1: Multiple Point Sources & 106,696,093 \\
2: Extended & 6,624,111 \\
3: Extended and Additional Sources & 712,224 \\
\hline
TOTAL & 1,375,008,574 \\
\end{tabular}
\caption{Final Environment Flag Counts for SEAPipe results}
\label{tab:final_initial_env_flag}
\end{table}

\begin{table*}[]
\centering
\begin{tabular}{l | r | r }
Failure Code & Includes & Count \\ \hline
0: Insufficient Data & NotEnoughUsableTransits & 1,183,908,890 \\
& MaxGapLimitExceededTransits & \\
& Not attempted & \\
1: Image Reconstruction Failure & EmptyReconstructedImage & 1,167,784 \\
& MaxGapLimitExceededImage & \\
2: Image Segregation Failure & MissingPrimary & 232,904,821 \\
& NoSourcesFound & \\ 
& PrimaryTooFaintMultiple & \\
& ExtendedPrimaryTooFaintMultiple & \\
& NoPrimaryFoundSingle & \\
& NoPrimaryFoundMultiple & \\
3: Image Parameter Analysis Failure & ImageParamRejectsAll & 19,499 \\
\hline
TOTAL & & 1,418,000,994 \\
\end{tabular}
\caption{Final Failure Code Counts for SEAPipe failures}
\label{tab:final_failure_status}
\end{table*}

% systematic offset in initial comparison with AGIS
As part of the validation process within the cycle~4 processing, the SEAPipe astrometric parameters were compared against the AGIS results for the same sources. 
This revealed small systematic offsets between the AGIS and SEAPipe astrometric parameters which correlated with the scanning law.
Investigations revealed the SEAPipe processing to be at fault, and this issue was resolved. 
However, correcting the SEAPipe cycle~4 results would have meant reprocessing the data from the beginning of the image parameter analysis.
Consequently, it was decided that the at the time yet to be run epoch photometry analysis could be used to address this issue.
This processing would extract fluxes for the components identified by SEAPipe, and it would provide the positions as well.
These positions could then be used to produce updated astrometric parameters for these sources removing the systematic with AGIS.
This analysis did indeed successfully remove the systematic offset, however it resulted in underestimated errors in the secondary astrometric parameters. 
This is discussed further in Sect.~\ref{ssec:photometryValidation} and Sect.~\ref{ssec:secondary_astrometric_errors}.

\subsection{Photometry}
\label{sec:photometry}

The aim was for the SEAPipe source photometry to be produced using the same approach adopted for the \gaia{} photometric catalogue, which proceeds by first calibrating epoch fluxes.
However, SEAPipe itself does not produce epoch fluxes; it only fits a single flux per source in the image parameter analysis.
Consequently, additional processing is required to extract epoch fluxes for the primary and secondary sources.
This was done by reusing part of the IDU software, which fits a template to the window data.
This template needs to be generated using a flux ratio between the components and their projected separations.
This information was provided by SEAPipe; where as in IDU, this information was derived from the average of the AF2 to AF9 values within the individual FoV transits.
The epoch fluxes generated this way are then calibrated by applying the appropriate set of photometric calibrations and then the source photometry is produced as the weighted mean of the epoch fluxes.
We refer the reader to \cite{DR4-DPACP-281} for a detailed description of the photometric calibration process for \gaia{} DR4 and provide instead only a summary in this section for completeness.

The photometric calibration is composed by a large (LS) and small (SS) scale component \citep[see][]{DR1-DPACP-9}: the former deals with smooth, slowly varying response variations across the focal plane and the effect of flux loss, the latter instead represents a one-dimensional flat field and therefore deals with response variations at the pixel column level. For \gaia{}  DR4 the LS calibration has been divided in two components, named LS1 and LS2: the latter deals only with the colour component of the calibration model while the former deals with all other effects (essentially AC response variations and AC flux loss). The application of the LS2 calibration requires information on the source colour: for the SEAPipe primary components we used the mean value for the system obtained from the BP and RP synthetic photometry used in the PhotPipe catalogue generation process; when unavailable, a default colour of $G_{\textrm{BP}}-G_{\textrm{RP}}=1.5$ was used instead. Non primary components instead are always calibrated using the default colour since the appropriate colour information is never available. When forming the weighted mean source flux, outliers are rejected based on sigma clipping \citep[see alse][for additional details]{EDR3-DPACP-117}.

\subsubsection{Validation of Photometry}\label{ssec:photometryValidation}

During the validation, it was noticed that the errors returned for the secondary sources were significantly underestimated.
This was traced to a failure to propagate the flux ratio error into the secondary errors stored in the 
\texttt{AstroElementaries} (an internal \gaia{} format) created so that they could be processed by PhotPipe in the same way as standard \gaia{} sources.
In addition the impact of the use of the single flux value for each component from SEAPipe became apparent.
It had the effect of fixing the secondary flux as a proportion of the primary for all transits.
The consequence of this is that the epoch photometry of the components are totally correlated within a system and cannot be used for variability studies. Analysis of the faintest components in each system showed that the observed scatter was far less than expected for a source of that brightness. This is because the accuracy of all components is dominated by the flux from the brightest component in the system. Due to these issues, it was decided that no epoch photometry would be published from the SEAPipe processing.

Further analysis was carried out on the mean photometry of systems with sufficiently-wide separation to be allocated individual windows in some scans. This meant that the components also had photometry generated using the main photometric pipeline \citep{DR4-DPACP-281}. Comparisons with respect to the SEAPipe photometry indicated that the results for all components were not reliable. The decision was therefore taken not to include the SEAPipe photometry in \texttt{gaia\_source} unless this was the only source of photometry for the object (see Sect.~\ref{ssec:coin}). The mean photometry for all SEAPipe sources can still be found in \texttt{gaia\_source\_environment}, but with limited precision and no quoted accuracy.

Unfortunately, by the time these analyses were performed it was too late within the processing schedule to make any modifications for \gaia{} DR4.
%
%It should be stressed that the application of the photometric calibrations had no negative effect on the photometry.

\subsection{Detection sensitivity}
\label{sec:mcqa}
%-------------------------------------------------------------------
% figures
\begin{figure}
\includegraphics[width=\columnwidth]{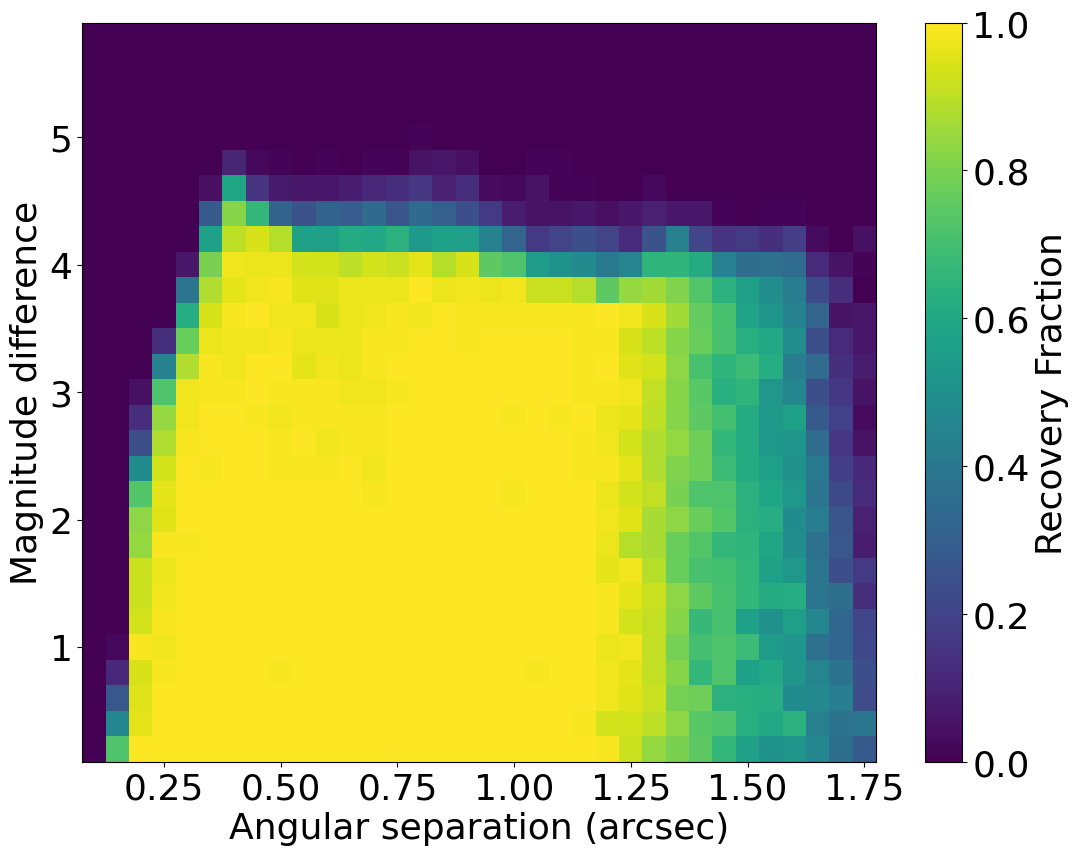}
\caption{The fraction of injected secondary sources which are recovered in the vicinity of primary \gaia{} sources with a \gmag~$\sim 14$ as a function of their angular separation and magnitude difference from their primary source.}
\label{fig:recovery_gmag14}
\end{figure}

\begin{figure}
\includegraphics[width=\columnwidth]{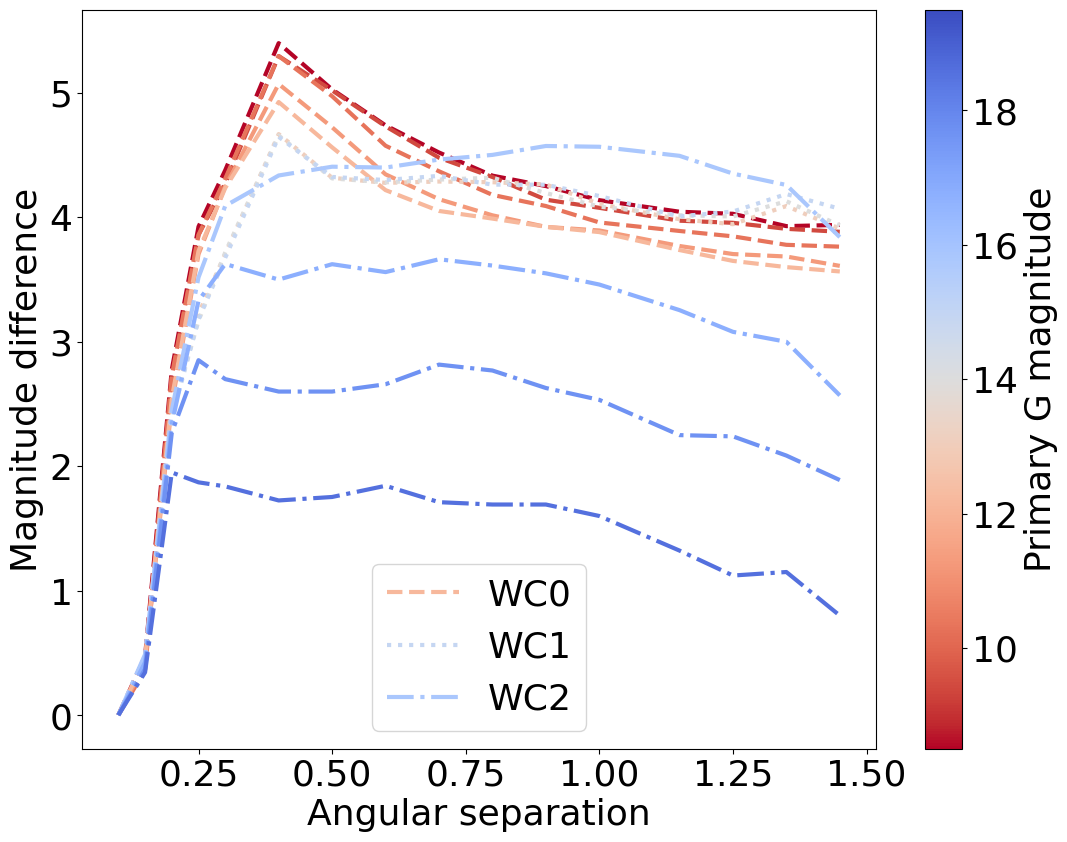}
\caption{The magnitude difference at which there is a 50\,\% chance of a
successful recovery for 12 different primary \gmag-magnitudes. The window-class (WC) that corresponds to the \gmag-magnitude of the primary source is also shown.}
\label{fig:fiftyfifty}
\end{figure}

\begin{figure}
\includegraphics[width=\columnwidth]{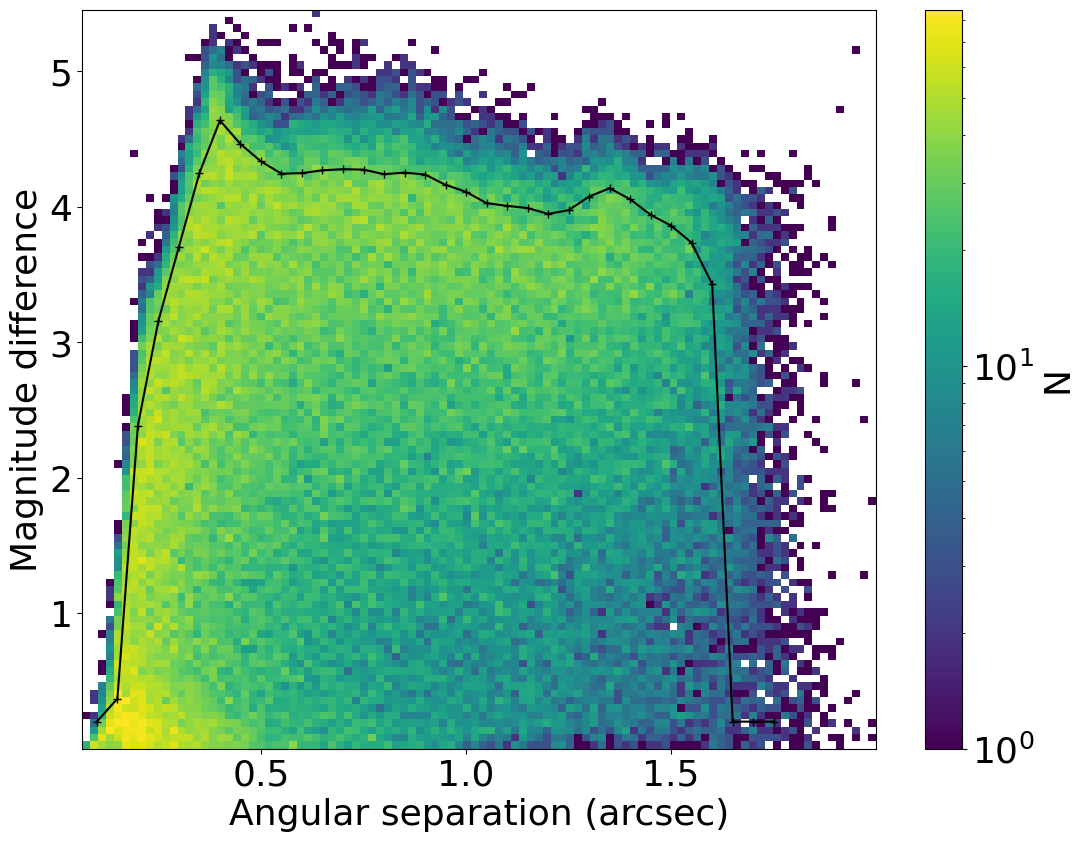}
\caption{The number of real SEAPipe detections in the vicinity of \gmag~$\sim 14$ primary sources, as a function of their angular separation and magnitude difference from their primary source.
The 50\,\% chance of a successful recovery around a \gmag~$\sim 14$ primary source is also shown, as evaluated from the injection-recovery tests.}
\label{fig:gmag14_reality}
\end{figure}
\begin{figure}
\includegraphics[width=\columnwidth]{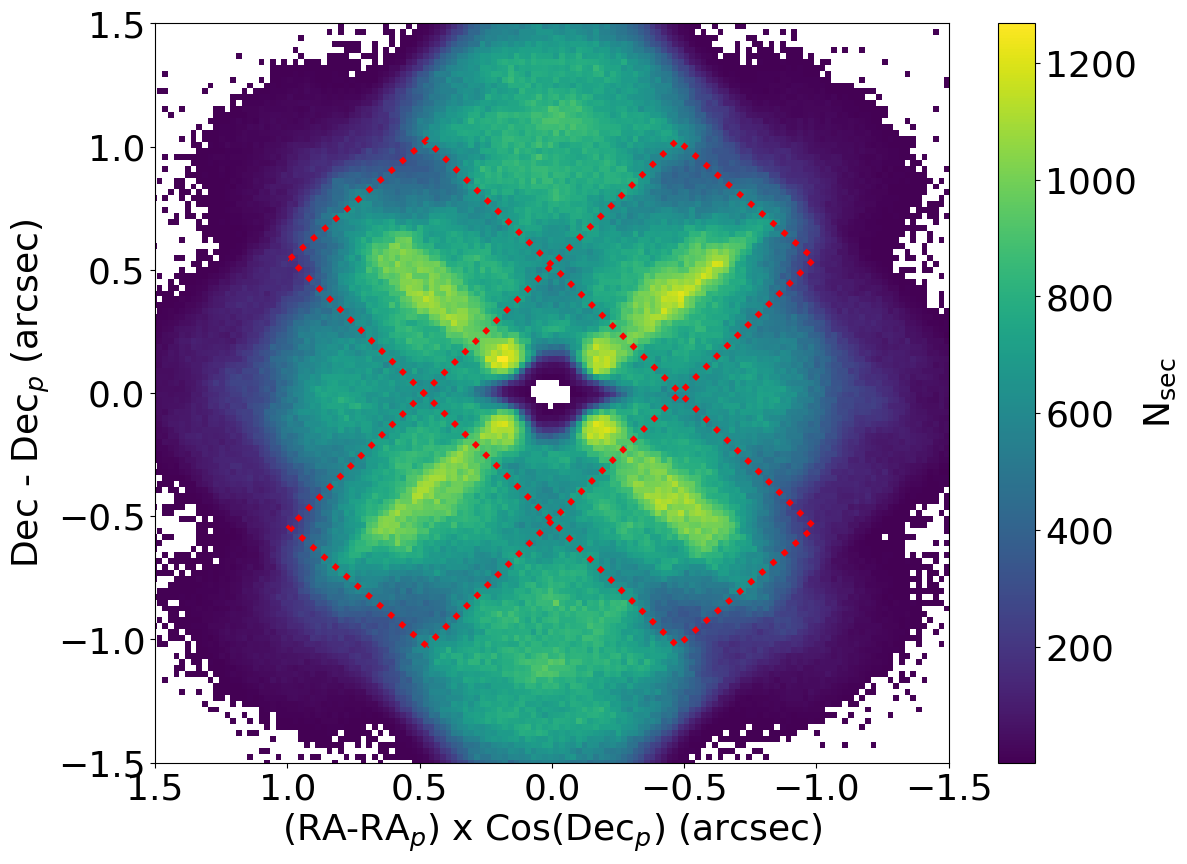}
\caption{The number of secondary sources as a function of their offset positions from their primary source in the region where $|\beta|<5^{\circ}$ and $265^{\circ} < \lambda < 275^{\circ}$ which corresponds to where the galactic centre passes closest to the ecliptic plane. North is up, east is left.
The dashed red rectangles indicate the orientation, corresponding to the dominant scan angle directions, and size of the AF windows assigned to sources with an on-board estimate of $\gmag > 16$.
Note that the position of these windows, assumes they are perfectly centred on their primary source.
}
\label{fig:lowlat_excess}
\end{figure}
\begin{figure}
\includegraphics[width=\columnwidth]{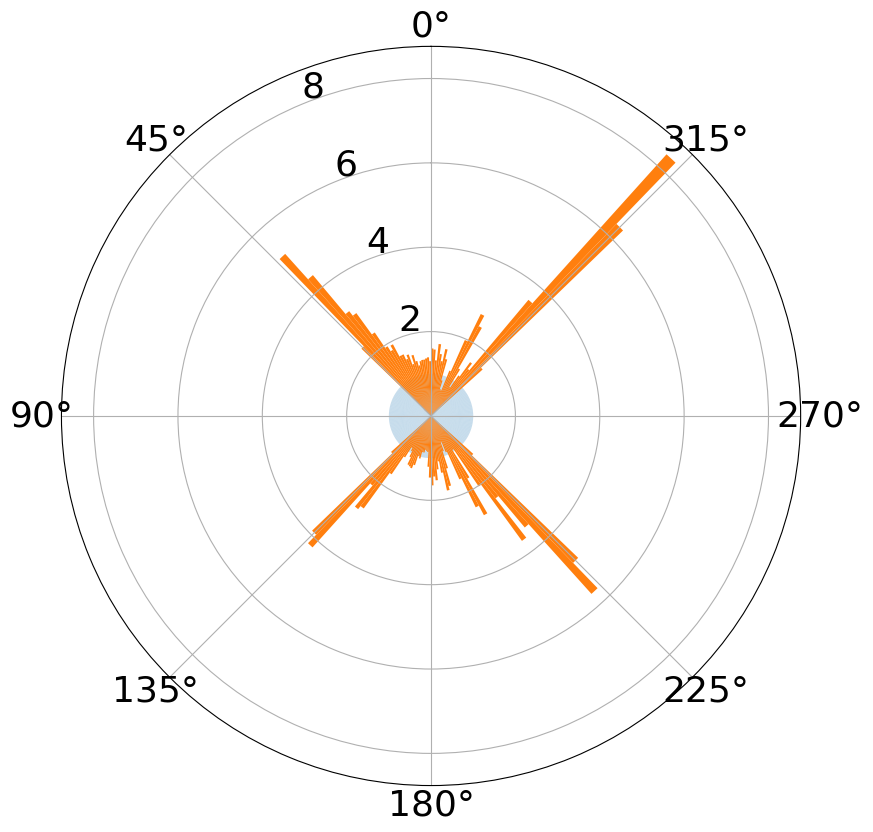}
\caption{The distribution of scan angles, in orange, in the region corresponding to the data in Fig.~\ref{fig:lowlat_excess}. 
The number of scans is normalised such that a uniform distribution, shown here in blue, would appear as a circle with a radius of one.
The scan angle is the position angle of the direction in which the FoV is moving (the AL direction), and it is $0^{\circ}$ when the FoV is moving towards the local North, and $90^{\circ}$ when it moves towards local East.
So as in Fig.~\ref{fig:lowlat_excess} North is up and East is left.
}
\label{fig:lowlat_excess_scanangle}
\end{figure}
\begin{figure}
\includegraphics[width=\columnwidth]{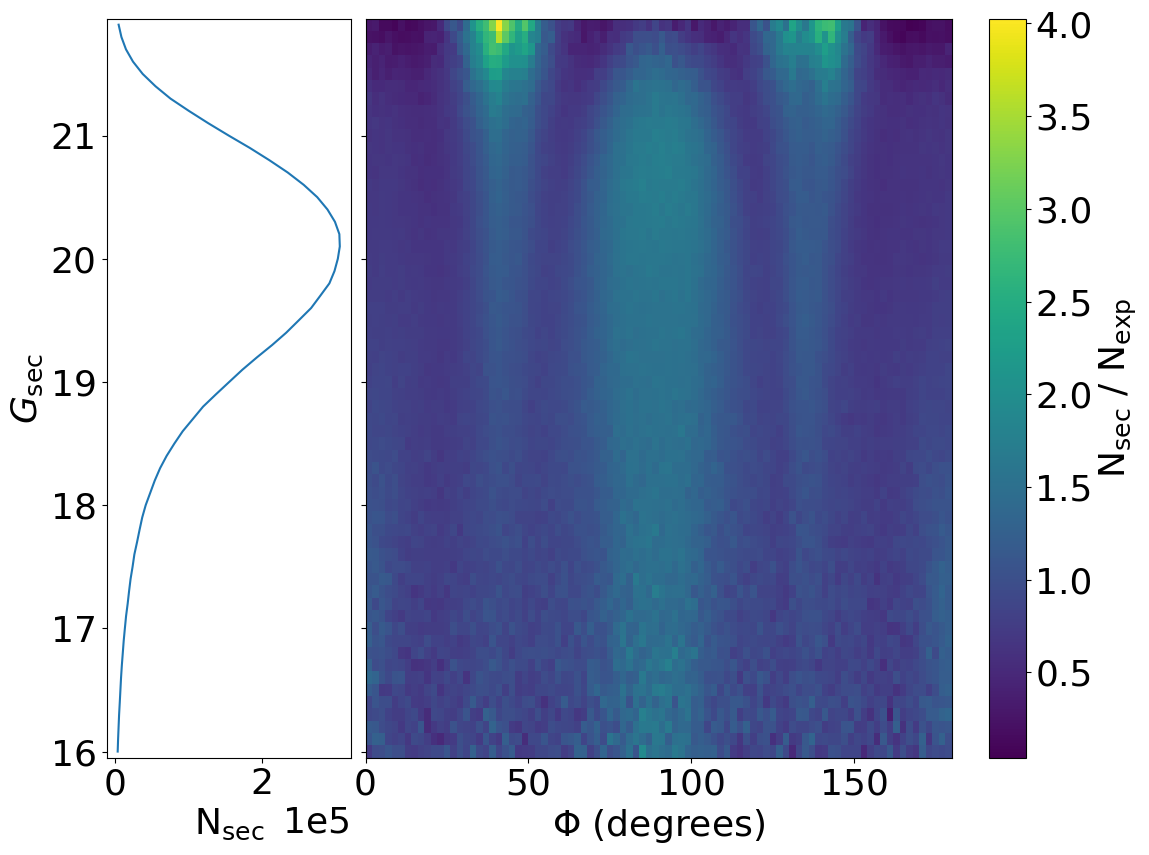}
\caption{Left: the number of secondary sources as a function of their reported \gmag-magnitude. 
Right: the excess in the number of secondary sources as a function their \gmag-magnitude and their angular position, $\phi$ in Fig.~\ref{fig:lowlat_excess}.
Here $\rm{N_{exp}}$ is the number of secondary sources expected in a given bin, assuming a uniform 
distribution of the secondary sources with position angle.
In other words, it is the total number of secondaries within the range of a given \gmag-magnitude bin divided by the number of position angle bins.
The value $\rm{N_{sec}}$ is the actual number of secondary sources in each bin. 
This then allows us to visualise the relative excess as a function of the position angle and to see how the excess varies as a function of magnitude.
Given that in terms of coverage and window orientation, a scan angle of $180^{\circ}$ is equivalent to one of $0^{\circ}$, we define $\phi=90^{\circ}$ as North/South and $\phi=0^{\circ}$ as East/West.
Note that this choice is motivated, to clearly show the excess in the North/South detections.
See the text for a discussion of the excess at $\phi \sim 45^{\circ}$ and  $\phi \sim 135^{\circ}$.
}
\label{fig:lowlat_excess_v_gsec}
\end{figure}

%-------------------------------------------------------------------

In \cite{seapipe_methods} we compared the completeness and purity of two versions of the SEAPipe pipeline, the vanilla and image subtraction pipelines. We demonstrated that the image subtraction pipeline was more complete at a given level of purity. 
However, for cycle~4 due to resource (personnel) limitations the vanilla pipeline was run.
The signal-to-noise ratio, S/N, which sources must reach to be reported by SEAPipe was set at S/N~$=10$. This is where we expect the purity of the vanilla pipeline to be $\sim 99$\,\% from the analysis presented in \cite{seapipe_methods}.

When comparing different pipeline or methods, we want to evaluate the completeness and purity of each pipeline or method given the expected underlying distribution of companions, to assess which gives the best performance.
However, for the \gaia{} DR4 processing, we want to assess the selection function of SEAPipe, as given a selection function its completeness for any underlying distribution of companions can be evaluated.
The full SEAPipe selection function is complicated by the non-uniform coverage of the sky both in terms of the number of transits and scan orientations. 
Here we present the investigations into the detection sensitivity of SEAPipe in cycle~4 which allow us to move towards understanding (and hence approximating) the true selection function.
This analysis was performed with injection-recovery tests.
By this we mean the injection (addition) of fake point sources using the known ELSFs of \gaia{} \citep{DR4-DPACP-195} into the window data of real \gaia{} sources.
This data is then processed in the usual way by SEAPipe to see which injected sources are recovered by the pipeline.
Figure~\ref{fig:recovery_gmag14} shows the recovery of injected companion sources around primary sources with a \gmag-magnitude of 14, as a function of their angular separation and magnitude difference from the primary source.
A similar pattern is seen around all primary source magnitudes, with no recoveries close to the primary source followed by a steep rise at slightly larger separations.
This may be seen in Fig.~\ref{fig:fiftyfifty} where the recovery as a function of \gmag-magnitude of the primary source is shown.
Here we show the magnitude difference at which there is a 50\,\% chance of recovery as a function angular separation for 12 different primary \gmag-magnitudes, ranging from $\gmag=8.5$ to $\gmag=19.5$, in one magnitude steps.
This avoids the window class boundaries at $G=13$ and $G=16$, so there is a clean division between different window classes, which are also shown in Fig.~\ref{fig:fiftyfifty}.
We see quite similar behaviour for the window classes WC0 and WC1, which correspond to the brighter sources. 
The limiting factor here is the magnitude difference and angular separation of the secondary source from the primary, indicating that it is residual flux from the primary which is preventing the detection of fainter companions.
The magnitude difference at which a secondary is discoverable rises steeply with angular separation, before peaking at an angular separation which corresponds to the edge of the region which always receives data from the AF windows on every transit.
Note this is slightly narrower than half the width of these AF windows due errors centring the window on the primary source.
The sensitivity then declines as the proportion of transits contributing to that image location which always receive AF window data declines.
For the faintest window class, WC2, the picture changes. The AF windows are narrower, and no peak in sensitivity is seen. After the initial steep rise in sensitivity with angular separation, the magnitude difference plateaus at different levels indicating that the detection sensitivity is driven by the noise floor rather than the residual flux from the primary source.

Figure~\ref{fig:gmag14_reality} compares the sensitivity as evaluated by injection-recovery tests to the actual secondary sources found in the vicinity of $\gmag=14$ primary sources.
This is broadly consistent with the distribution of companions we expect to see from \cite{robin2012} modulated by the area of the parameter space in which SEAPipe can make detections.
The true selection function of SEAPipe, however, is much more complicated, as is revealed by Fig.~\ref{fig:lowlat_excess}.
This figure shows the actual secondary sources detected by SEAPipe around primary sources, in a low ecliptic latitude region defined by $|\beta|<5^{\circ}$ and an ecliptic longitude range of $265^{\circ}<\lambda<275^{\circ}$. 
This region is where the Galactic centre passes closest to the ecliptic plane, and hence there are many secondary sources to find, and hence reveal any scan dependent effects.
As described in Sect.~\ref{sec:gaia_need_to_knows_for_seapipe} at very low ecliptic latitudes most passes occur in one of two roughly orthogonal orientations, in which the actual directions are dependent on the ecliptic longitude.
These roughly orthogonal directions are apparent in the pattern made by the secondary sources in Fig.~\ref{fig:lowlat_excess}.
These dominant directions are also seen in Fig.~\ref{fig:lowlat_excess_scanangle}, which shows the distribution of scan angles in this low ecliptic latitude region.
The scan angle, $\theta$, describes the direction in which the FoV is moving, towards local North $\theta=0^{\circ
}$ and towards local East $\theta=90^{\circ}$.
As well as the cross pattern aligned with the dominant orientations seen in Fig.~\ref{fig:lowlat_excess}, there is also an oval patten of detections with the longer dimension aligned North-South.
This also arises from the uneven coverage due to the scanning law.
The SM windows also used by SEAPipe, have the same AC width as the AF windows, but are much wider in the AL direction.
While the area between the cross-pattern receives data from the SM windows from both dominant orientations, the North-South direction also receives data from the the long-dimension of the SM windows for those FoV transits in between the two dominant directions whereas the East-West direction does not; there being no FoV transits in these directions as seen in Fig.~\ref{fig:lowlat_excess_scanangle}.

The nature of the cross-pattern, with the excesses occurring in locations corresponding to those covered by the middle of the AF windows from the dominant directions gives rise to a probable explanation.
The image reconstruction algorithm used by SEAPipe \citep{harrison11} was designed to suppress the flux of the primary in the long one-dimensional AF samples in the outskirts of the image.
However, in the case of a real source lining up with one of the dominant scan directions the sheer number of scans would make it more likely to have a higher flux value in the resultant reconstructed image, and hence more likely to be detected by SEAPipe.
If this were the cause we would expect this scan direction dependent excess to increase for fainter secondaries, and this is indeed the case as may be seen in Fig.~\ref{fig:lowlat_excess_v_gsec}.
Here the excess is shown as a function of the magnitude of the secondary source, and the angular position of the source is indicated by the parameter, $\phi$. 
Each bin is normalised by the number of sources expected assuming a uniform angular distribution of secondary sources with that magnitude.
The number of secondary sources at each magnitude is shown in the histogram plotted on the left of Fig.~\ref{fig:lowlat_excess_v_gsec}.
While of the right, the line at $\phi \sim 45^{\circ}$ corresponds to the excess detections in the $ 45^{\circ}-225^{\circ}$ direction, while that at $\phi \sim 135^{\circ}$ corresponds to the excess in the $135^{\circ}-315^{\circ}$ direction.
In both of these lines the excess in the number of source increases steeply for the faintest secondaries, in contrast to the the excess detections in the North-South direction, seen around $\phi\approx90^{\circ}$, due to the extra SM coverage in this region (as opposed to the East-West direction).

Injection-recovery test have confirmed both the oval pattern and the increased sensitivity in directions aligned with the dominant scan angle directions, hence confirming these effects do indeed affect the detection of real sources.

%-------------------------------------------------------------------
\section{Source Consolidation}
\label{sec:scon}
%%This section describes how SCON is processing the SEAPipe results
%-------------------------------------------------------------------
% Source Consolidation figures
%-------------------------------------------------------------------
\begin{figure}
\centering
\includegraphics[width=\columnwidth]{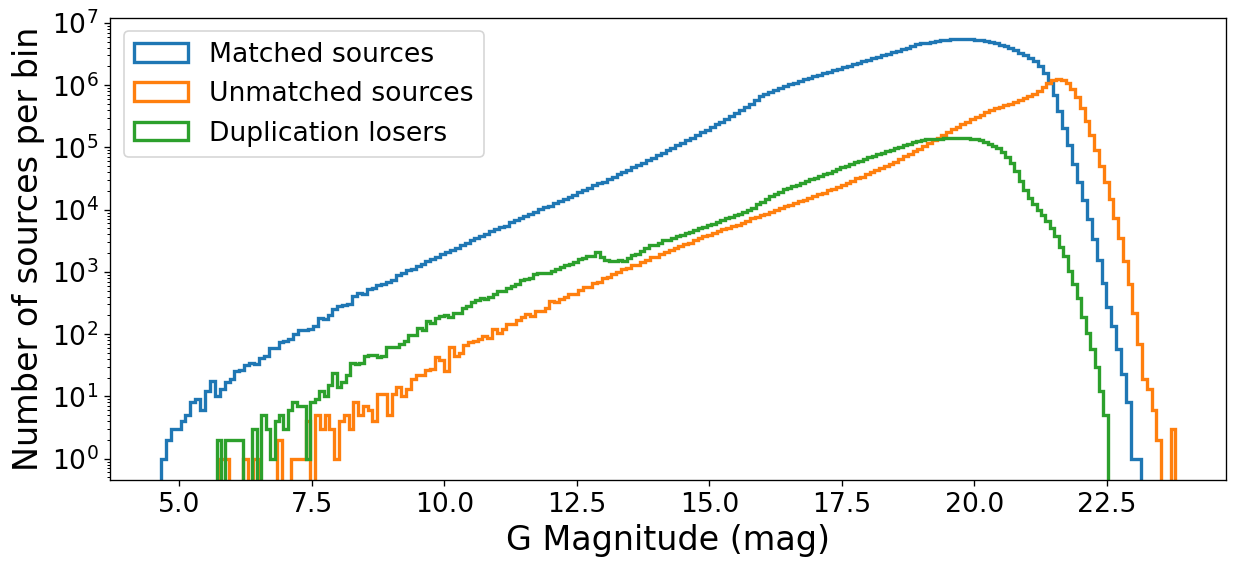}
  \caption{Magnitude distribution of the SEAPipe sources, distinguishing between sources unmatched to any source from the main catalogue (orange), sources matched to at least one source from the main catalogue (blue), and sources considered duplicates of at least one of the latter (green).}
  \label{fig:phot-dist-seapipe-scon}
\end{figure}

\begin{figure}
\centering
\includegraphics[width=\columnwidth]{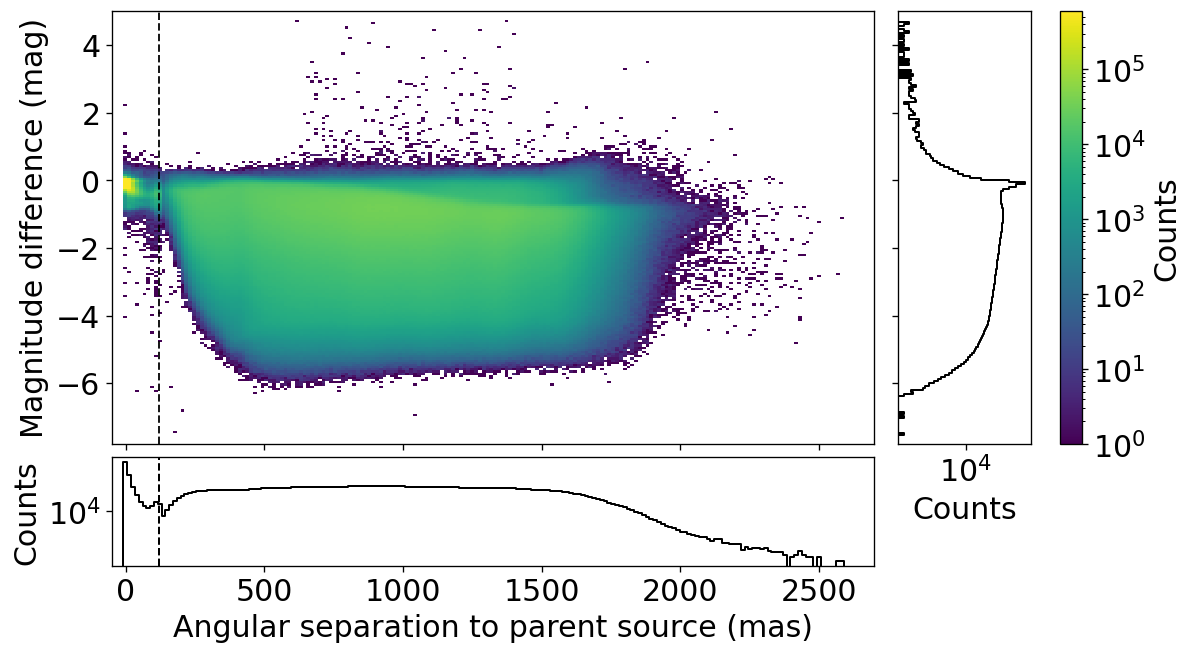}
\includegraphics[width=\columnwidth]{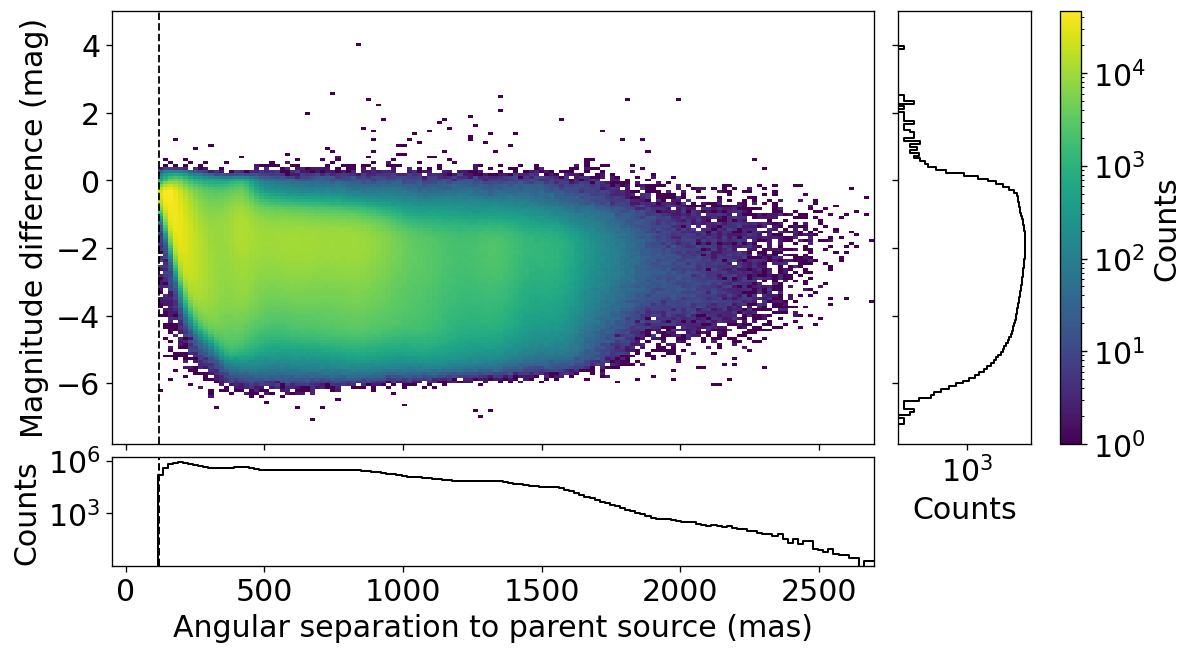}
\caption{2D histograms of the magnitude difference versus angular separation against their parent source for matched (top panel) and unmatched (bottom panel) SEAPipe sources, together with collapsed 1D histograms along each axis. The 2D histograms are colour-codes with the source density. 
The magnitude difference corresponds to that of the parent source ID minus the SEAPipe magnitude. In those, the unreliable \gmag-magnitudes (As indicated by the field \texttt{unreliable\_g} in table \texttt{all\_source\_photometry}) from the parent sources have been ignored. 
For matched sources, the regime at very small separation and small magnitude differences correspond to the primary sources, where the parent source is detected again by SEAPipe at a very similar position. The rest of the sources correspond to secondary sources. 
See text for details.}
\label{fig:separation-magdiff}
\end{figure}
\begin{figure}
\centering
 \includegraphics[width=\columnwidth]{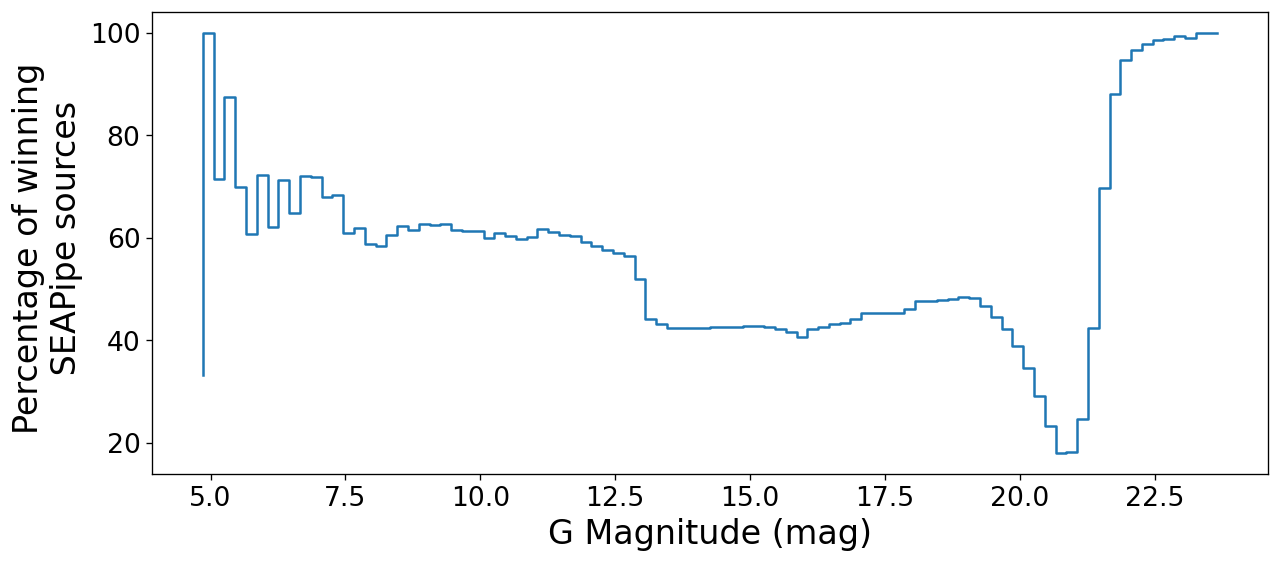}
  \caption{Percentage of winning SEAPipe sources over their AGIS match in function of the SEAPipe \gmag-magnitude.}
  \label{fig:sea_winning_percentage}
\end{figure}
%-------------------------------------------------------------------
% AGIS comparison figures
%-------------------------------------------------------------------
\begin{figure*}
\centering
\includegraphics[width=0.33\textwidth]{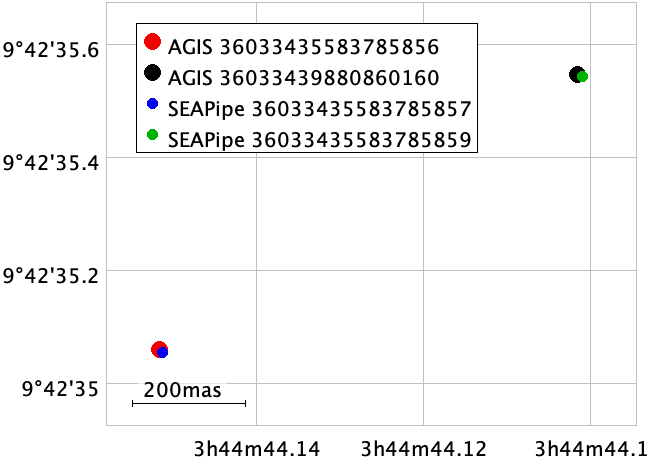}
\includegraphics[width=0.33\textwidth]{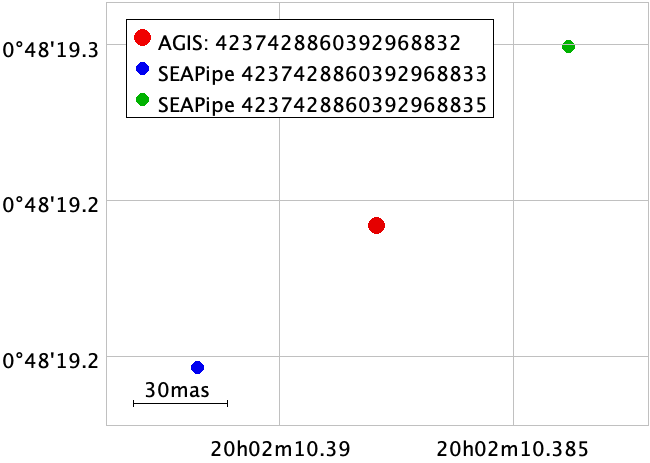}
\includegraphics[width=0.33\textwidth]{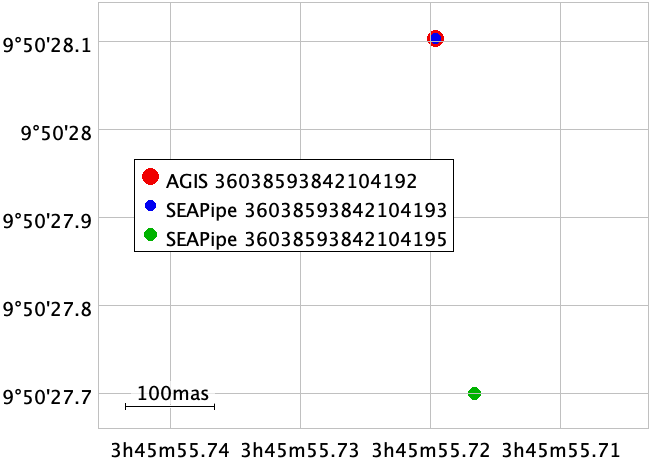}
 \caption{Illustration of the typical scene scenarios addressed by SEAPipe. Left panel: SEAPipe confirms all sources detected initially by the main catalogue XM processing. Centre panel: SEAPipe resolves two sources where the main catalogue XM only detected the blended photocentre of the two. Right panel: SEAPipe discovers an additional source around the parent source.}
  \label{fig:seapipe-scene}
\end{figure*}
\begin{figure}
    \centering
    \includegraphics[width=\hsize]{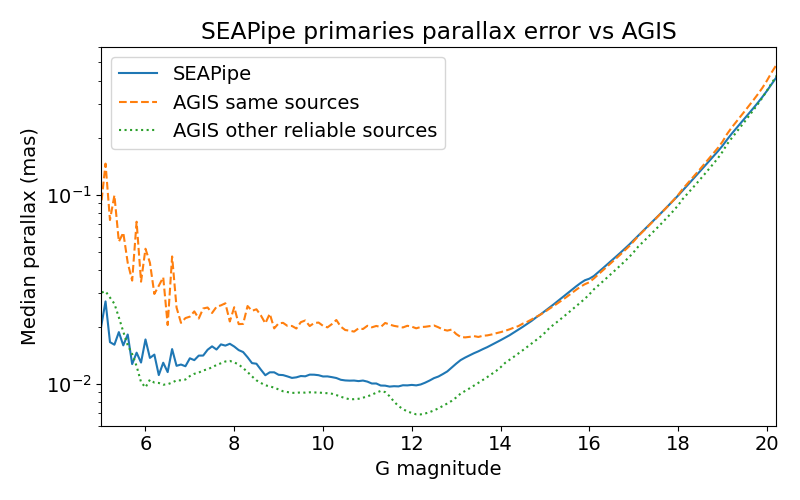}
    \caption{Median parallax error vs \gmag-magnitude. Three data sets are shown: SEAPipe primaries, the associated AGIS solutions, and AGIS objects not in SEAPipe scenarios with reliable astrometry.}
    \label{fig:sea42_primaries_parallax_error}
\end{figure}
\begin{figure}
    \centering
    \includegraphics[width=\hsize]{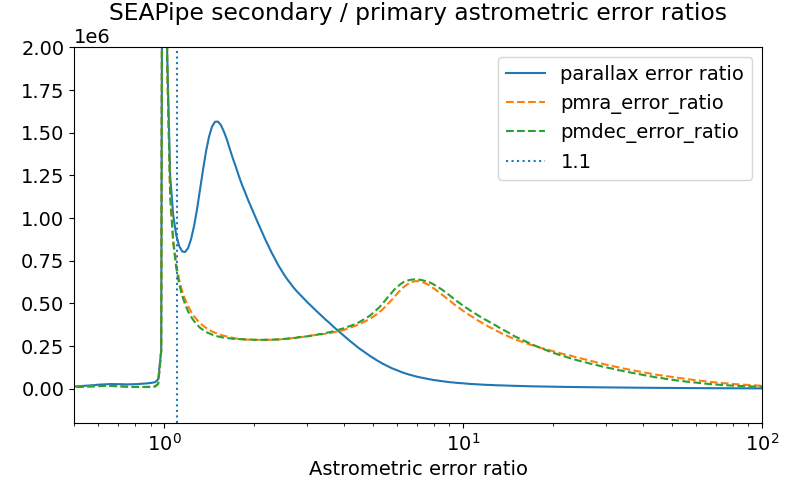}
    \includegraphics[width=\hsize]{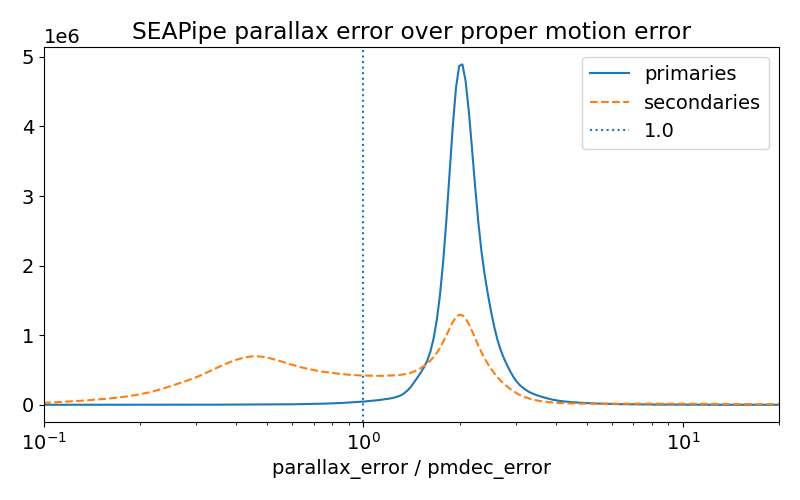}
    \includegraphics[width=\hsize]{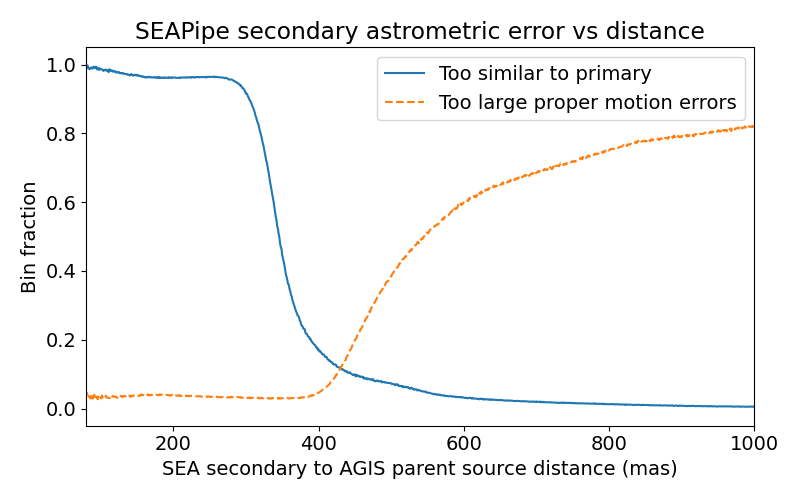}
    \caption{SEAPipe secondary component astrometric errors. Top: secondary over primary parallax and proper motion ratios. Middle: parallax error over proper motion error for primaries and secondaries. Bottom: Fraction of anomalous secondary astrometric errors as a function of the separation to the parent source.}
    \label{fig:sea42_secondaries_astrometric_errors}
\end{figure}
%-------------------------------------------------------------------

The sources reported as multiple by the SEAPipe analysis are processed further through two additional modules. The first one is called the Source Consolidator (SCON) and it essentially analyses whether the sources detected by SEAPipe have also been processed by other modules. The second one is called the Consolidation Integrator (COIN), and it is responsible for the construction of the \texttt{gaia\_source} table. This section summarises how these modules work and how their results are published the context of the SEAPipe processing. More details about these modules is given in the \gaia{}  DR4 on-line documentation \citep{2026gdr4.reptE..18U}.

\subsection{The Source Consolidator}
\label{ssec:scon}

This module performs the following successive operations:

\begin{itemize}
\item Assignment of a unique Source ID to each of the sources detected by SEAPipe in non-isolated source environments.
\item Identification of internal SEAPipe duplicated sources.
\item A cross-match of the SEAPipe sources against those from the main catalogue (AGIS, \cite{DR4-DPACP-208}), and against those from the Crowded Field analysis pipeline \citep{DR4-DPACP-204} respectively\footnote{In \gaia{}  DR4, the cross-match between SEAPipe and the SIFCF sources could not be run within SCON as such, and instead was obtained from an ADQL query. See the on-line documentation for further details.}. %This is the SIFCF paper.
\item An assessment of the best astrometry for those source pairs identified in the previous steps.
\end{itemize}

For the first step, the source ID assignment is based on the \texttt{source\_id} of the source around which the environment was analysed (so-called \texttt{parent\_source\_id}). For each component found in that environment, the least-significant bits of the  \texttt{source\_id} (so-called ``component" bits, \cite{LL:BAS-020}) are incrementally set, leading to a list of new unique source IDs. There are 217,242,690 such unique source IDs created by SEAPipe in \gaia{}  DR4 and those are tabulated in \texttt{gaia\_source\_environment}.

Not all of those sources are genuinely unique as the environment of close-by parent sources will overlap, leading to certain components being identified more than once by SEAPipe. SCON considers that two such sources are duplicates of one another if they are separated by less than 80\,mas. In those cases, SCON will choose one ``winner" and one ``loser", whereby the latter will not be considered in the subsequent cross-matching steps. In total there are 9,848,710 sources involved in a duplication scenario: 4,923,149 winners and 4,925,561 losers. The difference in those respective numbers is due to the fact that there can be multiple duplicates in such scenarios. The duplicate and duplicated sources can be identified in \texttt{gaia\_source\_environment} through the field \texttt{astrometric\_duplicate\_source\_id}.

The third step consists in performing a positional cross-match between the SEAPipe sources and those sources processed by the core astrometry module (AGIS, \cite{DR4-DPACP-208}) and by the Crowded Field (CF) analysis pipeline \citep{DR4-DPACP-204} respectively. For this, a cross-match radius of 120\,mas has been used. The result of these two cross-matches is summarised in Table~\ref{tab:scon-xm-results}. In this table, the SEAPipe sources are separated into primary and secondary sources. The former correspond to sources considered to be the same as the parent source ID -- this is indicated with field \texttt{matched\_to\_parent} in \texttt{gaia\_source\_environment}. The duplicate sources indicate how many sources were ignored in the respective cross-matches for being considered duplicates of another better quality source. As such, those duplicates are not accounted for in the unmatched source records, but they will still be tagged as unmatched in the archive table (\texttt{matched} = false). %It should be noted that, even though SEAPipe was run based on a preliminary version of the AGIS astrometry, the SCON cross-match was performed against the final DR4 astrometry. This is because the SEAPipe positions are output as an offset with respect to the centre of the image. When a new AGIS solution is used in the cross-match, the updated SEAPipe positions are computed with respect to the new AGIS astrometry, which effectively defines the position of the image centre.

\begin{table*}
\caption{Number of matched, unmatched and duplicate sources in each consolidation. See text for further details. \label{tab:scon-xm-results}}
\centering
\begin{tabular}{l | r r r r| r r| r r}
\hline\hline
Cross-Match type & \multicolumn{4}{c|}{Nb. of unique matched sources} & \multicolumn{2}{c|}{Nb. of unmatched sources} & \multicolumn{2}{c}{Nb. of dup. sources} \\ 
			     & AGIS & \multicolumn{2}{c}{SEAPipe} & CF 		      & SEAPipe & CF & SEAPipe & CF \\ 
			     &           & Primaries & Secondaries       &                            &                 &      &                 &  \\ \hline
SEAPipe vs AGIS & 205,934,187 & 103,365,757 & 89,088,603 &\multicolumn{1}{c|}{--} & 19,862,769 & \multicolumn{1}{c|}{--} & 4,925,561 & \multicolumn{1}{c}{--} \\ \hline
SEAPipe vs CF  & \multicolumn{1}{c}{--} & 1,132,336& 1,164,089 & 2,294,671 & 210,020,704 & 17,423,263  & 4,925,561 & 1,153  \\ \hline
\end{tabular}
\end{table*}

The main observations from the cross-match results are:

\begin{itemize}
\item SEAPipe contributes nearly 19 million new sources to the \gaia{}  DR4 catalogues. These are sources not detected by any other module and revealed by the environment analysis described in the previous sections.
\item In the cross-match against AGIS, there is a similar share between the primary (103,365,757 sources) and secondary (89,088,603 sources) matched components, the former being a bit larger. 
%This is because most of the environments analysed by SEAPipe have detected just one more source on top of the parent source. 
\end{itemize}

Figure~\ref{fig:phot-dist-seapipe-scon} shows the magnitude distribution of the matched and unmatched SEAPipe sources, indicating that those latter tend to lie at the faint end. It illustrates the power of SEAPipe in revealing faint sources where the main source detection algorithm could not detect them. Figure~\ref{fig:separation-magdiff} shows the distribution of the magnitude difference against the angular separation from the parent source for the matched and unmatched SEAPipe sources. In that plot, primary sources (i.e. those matched to their parent source ID) are generally found at low angular separation and magnitude differences. Secondary sources, on the other hand, can be found at separations spanning the whole size of the image analysed by SEAPipe, and the vast majority are fainter than their parent source. 

The last step in SCON consists in selecting the source with the best astrometry among the matched pairs. This involves a complex set of decision rules, especially in case of multiple matches, and we refer to the on-line documentation for further details \citep{2026gdr4.reptE..18U}. One particular aspect to take into account here is the fact that SEAPipe secondary sources are never selected as winning astrometry because their uncertainties are considered under-estimated.
This is due to the issue reported in Sect.~\ref{ssec:photometryValidation} which will be discussed further in Sect.~\ref{sec:agis_comparison}. 
The outcome of the cross-match and winner selection process is tabulated in \texttt{all\_source\_match} for the consolidation against AGIS, and in \texttt{crowded\_field\_source\_environment\_match}. Overall, the astrometry from SEAPipe is preferred over that from AGIS for about two third of the cases, and preferred over that from the Crowded Field pipeline for about half of the cases. This decision is then used in the processing module in charge of the \texttt{gaia\_source} (COIN), which we describe in the following section.
Figure~\ref{fig:sea_winning_percentage} shows the percentage of SEAPipe sources considered of superior astrometry quality over AGIS in function of the source magnitude. This number also accounts for SEAPipe unmatched sources, which are considered winning sources by construct, and thus contribute 100\% of the sources at the faint end.

\subsection{The Consolidation Integrator}\label{ssec:coin}

One of the novelties of \gaia{} DR4 is the strategy used to populate the \texttt{gaia\_source} table. We refer to \cite{DR4-DPACP-297} and the \gaia{} DR4 on-line documentation \citep{2026gdr4.reptE..18U} for the details of this implementation. In the context of SEAPipe, this means that when a source from the main catalogue was matched to a SEAPipe source considered to be of superior astrometric quality by SCON, its astrometry in \texttt{gaia\_source} is the one from the SEAPipe solution. 
These sources can be identified as \texttt{astrometry\_origin} $=$ \texttt{gaia\_source\_environment}, and there are 81,332,459 such sources in \texttt{gaia\_source}.
Strictly speaking, not all SEAPipe winning sources have superseded the astrometry from their AGIS match because the astrometry consolidation logics gives the highest priority to non-single-star solutions (\cite{DR4-DPACP-216}). On top of that, those SEAPipe sources considered unmatched to any source from the main catalogue have been added as new sources in \texttt{gaia\_source}. Since the same is done for Crowded Field sources unmatched to AGIS \citep{DR4-DPACP-204}, it can happen that the same object ends up being added to \texttt{gaia\_source} with two different source IDs and are thus potential duplicates. These sources are flagged as \texttt{both\_in\_gaia\_source} $=$ true in \texttt{crowded\_field\_source\_environment\_match} .

The logic described above for the astrometry is in principle also applied to the photometry. For the SEAPipe sources, however, no photometry superseding is applied in case of SEAPipe matched sources because the SEAPipe photometry overall is not yet considered reliable enough in \gaia{} DR4 (Sect.~\ref{sec:photometry}). Still, the photometric solution of eligible\footnote{Only SEAPipe sources processed by the image parameter analysis are considered eligible for \texttt{gaia\_source}} unmatched SEAPipe sources is featured in \texttt{gaia\_source}, but it should be used with caution. These sources can be identified as \texttt{g\_photometry\_origin} $=$ \texttt{gaia\_source\_environment}, and there are 17,408,738 such sources in \texttt{gaia\_source}.

%-------------------------------------------------------------------
% astrometric comparisons with AGIS 4.1
\section{Comparison with AGIS}
\label{sec:agis_comparison}
%-------------------------------------------------------------------

%Necessarily this comparison will need to be done with AGIS~4.1, given that this is the data that SEAPipe uses.
%But there could be discussion on the impact of that - versus the AGIS results which will appear in the DR4 catalogue.

%%This section describes the astrometry performance against AGIS

We discuss in this section how the SEAPipe astrometric solution compares to that from AGIS (\cite{DR4-DPACP-208}). This comparison concerns two aspects of the SEAPipe processing: the scene resolution, i.e. the ability to detect sources during the image segregation (Sect.~\ref{sec:seapipe_results}), and the quality of the astrometric solution as such, i.e.\ the accuracy and precision of the parallax and proper motion derived from the fit. 

\subsection{Scene resolution}

In the scene resolution, there are typically three main scenarios, which are illustrated in Figure~\ref{fig:seapipe-scene}. 
\begin{itemize}
\item The scene derived from the main catalogue Cross-Match processing \citep{2026dr4reptE...3C} and that from SEAPipe agree overall: in this case, SEAPipe is essentially proposing an alternative astrometry and is confirming the source detection from the main cross-match.
\item The main catalogue Cross-Match processing, combined with the AGIS astrometric solution, could not resolve the scene properly and the parent source is effectively the photocentre of (generally) two distinct sources that remain blended at this processing level. In this case, SEAPipe can often resolve the blended sources into two separate SEAPipe components.
\item The main catalogue Cross-Match processing could only detect one of the two, or more, sources detected by SEAPipe in the stacked image. This is the scenario applying to the unmatched SEAPipe sources described in the previous section.
\end{itemize}

\subsection{Astrometric solution quality}

When SEAPipe sources are matched to sources from the main catalogue, their astrometry can be directly compared to that from the AGIS processing. In that context, it is important to distinguish between the primary from the secondary components introduced in Sect.~\ref{ssec:scon}. This is described in the following sections. 

\subsubsection{Primary component astrometric errors}

Figure~\ref{fig:sea42_primaries_parallax_error} shows the median quoted parallax error as a function of \gmag-magnitude for SEAPipe primaries, for the same stars analysed by AGIS and by AGIS stars not involved in SEAPipe scenarios having reliable astrometry (not flagged as unreliable). Similar results are found for the proper motions. SEAPipe reports smaller astrometric errors than AGIS for bright primary components. However, they are still larger than AGIS formal errors for stars not in the close neighbour situations explored by SEAPipe. This is consistent with SEAPipe providing a better fit than AGIS for non-isolated bright objects, almost reaching the precision floor set by regular AGIS stars.

\subsubsection{Secondary component astrometric errors}
\label{ssec:secondary_astrometric_errors}

Astrometric errors are much worse behaved for secondary components. 
Figure~\ref{fig:sea42_secondaries_astrometric_errors} shows three illustrative plots. The top panel shows the ratio between the secondary and primary parallax and proper motion errors. This diagram reveals several oddities. First, there is a strong peak with unity value (truncated -- it is four times as high as shown in the figure). This means the quoted errors for the primary and secondary components are virtually the same, even though secondaries are typically fainter by up to four magnitudes.
This results from the issue described in Sect.\ref{ssec:photometryValidation}, which caused the errors to be under reported for the secondary sources. 
This propagated through to the errors in their astrometric parameters, as this data was used to produce updated astrometric parameters in order to remove the small systematic offset found in the initial comparison with AGIS, as described in Sect.~\ref{sec:cycle4_overview}.

Second, there are secondary peaks corresponding to larger astrometric errors for the secondaries. However, the increase in proper motion errors is unexpectedly larger than that for parallaxes. This is unphysical. The middle panel provides additional insight. Parallax errors  divided by declination proper motion errors are shown for SEAPipe primaries and secondaries. Primaries show a strong peak centred on values larger than unity. This is consistent with the expectations for \gaia{} DR4 comprising 5.5~yr of data and is used when comparing the astrometric errors from AGIS and SEAPipe respectively in the consolidation described in Sect.~\ref{ssec:scon}. Two distinct peaks are revealed for secondaries: one peaking at a similar value to that of the primaries, and another one centred at around 0.45. No reasonable explanation can be found for such large proper motion errors when compared to parallaxes. An arbitrary threshold of unity is used to identify unusually large secondary proper motion errors. Finally the bottom panel shows the fraction of suspicious SEAPipe secondary astrometric errors as a function of the distance to the parent source. Secondaries almost always have too similar astrometric errors to their primaries up to distances around $\sim$350~mas. Too large proper motions are found at larger distances, with their fraction increasing with distance, although never fully dominating the statistics. Summarizing, a majority of secondary astrometric formal errors are anomalous for one of the two reasons described. This is the rationale behind the fact that secondary sources are always be considered ``losers" during the consolidation step of the SCON processing (Sect.~\ref{sec:scon}). Users are thus encouraged to determine their own astrometric uncertainty estimates for SEAPipe secondaries.

%In the following, however, the comparison with the AGIS astrometry is not restricted to the primary sources

%-------------------------------------------------------------------
\section{Discussion}
\label{sec:disscussion}

\gaia{} DR4 is the first data release in which the SEAPipe results have been integrated into the \gaia{} catalogue.
It is a necessary part of of the \gaia{} processing, if the full potential of the \gaia{} mission is to be attained.
Otherwise, if the companions of \gaia{} sources which share the same window data are not accounted for, they will contaminate the measurements of the \gaia{} source which triggered the collection of this data on-board \gaia{}.

While there were issues in the SEAPipe processing for cycle~4, these were discovered during the validation of its outputs, and its results still provide valuable contributions to the \gaia{} DR4 catalogue.
These improvements are best demonstrated by Fig.~\ref{fig:seapipe-scene} and Fig.\ref{fig:sea42_primaries_parallax_error} in Sect.~\ref{sec:agis_comparison}.
These show how SEAPipe can reveal a "single" source, is nothing of the kind and is really the photo-centre of a blend, and how the astrometric parameters of sources with companions are improved almost to the level of the AGIS reliable (isolated) sources.

The issues discovered during the cycle~4 processing will be addressed in cycle~5, where it is also planned to run the image subtraction version of SEAPipe.
As demonstrated in \cite{seapipe_methods} this will increase the sensitivity of SEAPipe to companions with small angular separations, where we expect many companions \citep{robin2012}. This will result in a greatly enhanced number of companions retrieved, and consequent improvements in the astrometric parameters of their parent sources.

%--------------------------------- Acknowledgements ---------------------------------
\begin{acknowledgements}
This work presents results from the European Space Agency (ESA) space mission {\it Gaia}. {\it Gaia} data are being processed by the {\it Gaia} Data Processing and Analysis Consortium (DPAC). Funding for the DPAC is provided by national institutions, in particular the institutions participating in the {\it Gaia} Multilateral Agreement (MLA). The {\it Gaia} mission website is \url{https://www.cosmos.esa.int/gaia}. The {\it Gaia} archive website is \url{https://archives.esac.esa.int/gaia}. The detailed list of acknowledgements for the {\it Gaia} mission and data processing can be found in \citet{DR4-DPACP-297} and at \url{https://gea.esac.esa.int/archive/documentation/GDR4/Miscellaneous/sec_acknowl}. Instructions for how to acknowledge the use of {\it Gaia} data are given at \url{https://www.cosmos.esa.int/web/gaia-users/credits}.
This work has been financially supported by the United Kingdom Space Agency, through the following grants to the University of Cambridge, ST/W002469/1, ST/X00158X/1, ST/Z000459/1.
This work used IRIS computing resources funded by the Science and Technology Facilities Council (UK).
This work was supported by the Spanish MICIN/AEI/10.13039/501100011033 and by "ERDF A way of making Europe" by the European Union through grant PID2021-122842OB-C21 and PID2024-157964OB-C21, and the Institute of Cosmos Sciences University of Barcelona (ICCUB, Unidad de Excellence Mar\'{\i}a de Maeztu) through grant CEX2024-001451-M and the project 2021-SGR-00679 GRC de l'Ag\`encia de Gesti\'o d'Ajuts Universitaris i de Recerca (Generalitat de Catalunya).
\end{acknowledgements}
%---------------------------------  BIBLIOGRAPHY  ---------------------------------
\bibliographystyle{aa} % style aa.bst
\bibliography{seapipe} % your references Yourfile.bib

\end{document}